# Dodecagonal tilings and their approximants as an average of two hexagonal lattices

Daria A. Ryzhikova, Aleksey S. Roshal, Olga V. Konevtsova, Dmitrii V. Chalin and Sergei B. Rochal[*]

*Faculty of Physics, Southern Federal University, 344090 Rostov-on-Don, Russia*

Dodecagonal quasicrystals are observed in an expanding range of materials, from metallic alloys to soft-matter systems and nanostructured films. Here we show that many dodecagonal tilings related to real quasicrystalline structures can be constructed as constrained averages of two triangular lattices rotated by 30° relative to each other. The nodes comprising a tiling are selected from a set of midpoints located between the crystallographic positions of two lattices. The selection incorporates simple geometric constraints on distances between the positions that generate neighboring midpoints. Using this approach, we obtain not only square–triangle (S–T) tilings with shields or narrow rhombi but also packings composed exclusively of square and triangular tiles, as well as various defective and random S–T configurations. As we show, small irreducible distortions of the superimposed triangular lattices (e.g., their antiphase rotation) are equivalent to phason strains, providing a clear real-space approach that yields dodecagonal approximants with hexagonal and square symmetries. Finally, we consider the tilings that correspond to the constrained averages of honeycomb lattices and rationalize the mathematical concepts of multidimensional crystallography in terms of structural relations between two superimposed lattices.

## I. INTRODUCTION.

The discovery of quasicrystals (QCs) by Shechtman in 1984 [1] fundamentally changed our understanding of possible types of long-range order in condensed matter systems. Unlike classical crystals, which are described by space groups of symmetry, quasicrystals exhibit “forbidden” rotational symmetries (5-, 8-, 10-, and 12-fold) while preserving aperiodic long-range order [2–4]. A variety of quasicrystalline phases have been observed in numerous binary and ternary metallic alloys [1–4], including dodecagonal ones in Mn- and transition-metal-based systems [5–8]. Nonmetallic inorganic QCs with dodecagonal symmetry have also been discovered in a number of systems, such as mesoporous silica, oxide thin films, and superlattices of colloidal nanocrystals [9–12]. This symmetry is extremely common among two-dimensional soft-matter systems. It is realized in liquid-crystalline mesophases [13], block copolymers [14-15], micellar solutions [16], suspensions of microspheres [17], and even in packings of monodisperse colloidal nanocrystals [18].

Most known dodecagonal systems exhibit rather imperfect order, whose formation is usually attributed to entropy maximization, as demonstrated in the pioneering work of C. L. Henley [19-20]; see also Ref. [11]. Such packings, mainly consisting of square and triangular tiles, can be obtained within various molecular-dynamics approaches [21–24]. The most perfect square–triangle (S–T) order is provided by a purely geometric inflation model [20, 25]. Dodecagonal tilings that regularly include additional types of tiles can be generated by methods of multidimensional crystallography from periodic higher-dimensional lattices [26] or by applying matching rules [27]. A highly ordered S–T tiling that does not contain tiles of other types can also be obtained within the framework of the density-wave approach and Landau theory [28].

For all known dodecagonal structures, the presence of triangular tiles is essential, and, as we show in this work, a series of dodecagonal tilings can be deduced as constrained averages of two identical triangular (simple hexagonal) periodic lattices, rotated by 30° relative to each other and having a period close to the length of the quasicrystalline translations. The periodic lattices employed in the present theory can be associated with the periodic average structures (PASs), which are generated by averaging the underlying tiling [29]. Physically, a PAS provides a periodic grid around whose sites the tiling nodes are located with maximum density [29–30].

PASs have previously been widely employed to analyze the physical properties of QCs and to construct their models. For example, PASs associated with subsets of strong Bragg reflections were used to define pseudo–Brillouin zones in quasicrystals [31-32] and played an important role in studies of structural relationships and phase transitions between approximants and quasicrystals [33-34]. Related structural concepts have also been extended to exotic tilings with 7-, 9-, 11-, 13-, and 15-fold symmetries [35]. The PAS approach has been extensively applied in diffraction studies of metallic quasicrystals with different degrees of order [36-37], as well as in a number of soft-matter systems, including colloidal quasicrystals [38], and even in the theory of metamaterials, particularly in studies of phononic and photonic quasicrystals [39–40].

Although it has long been known that the vertices of an octagonal quasicrystal lie in midpoints between crystallographic positions belonging to two identical square lattices rotated by 45° relative to each other [41], the problem of constructing distinct tilings from hexagonal lattices gained greater significance after the discovery of a bilayer graphene quasicrystal in 2018 [42]. The aim of the present work is to develop simple

*Contact author: rochal_s@yahoo.fr

and intuitively clear geometric concepts describing the relationship between dodecagonal aperiodic and relevant periodic structures, as well as the mechanism of the structural transformation between a quasicrystal and its periodic approximant.

The rest of the Article is organized as follows. In the next Section we derive a series of dodecagonal tilings as the average of two triangular lattices. For this purpose, we introduce a set of midpoints located between the crystallographic positions of two lattices. Each midpoint, with coordinates $\mathbf{R}_i$, is paired with a half-difference vector $\mathbf{A}_i$ such that $\mathbf{R}_i \pm \mathbf{A}_{\mathrm{i}}$ give the positions of the two generating lattices. The node with coordinates $\mathbf{R}_i$ is included in the tiling under simple constraints on the lengths of vectors $\mathbf{A}_{\mathrm{j}}$ that characterize the considered and neighboring midpoints. Along with S–T tilings that include an additional third type of tiles, this approach enables the construction of more common types of tilings, consisting only of square and triangular tiles.

Then, in Section III, we consider small relative irreducible homogeneous distortions of the two triangular lattices that are averaged. As we show, if the components of the distortion tensors of these lattices have equal magnitudes and opposite signs, it results in the so-called phason-strained tilings [43], which include various aperiodic and periodic structures, specifically, dodecagonal approximants. Within the present theory, the concept of phason strain acquires a clear geometric meaning unrelated to multidimensional crystallography. Next, Section IV examines dodecagonal tilings that arise as the average of two honeycomb lattices. Finally, we consider the relations between the developed theory, moiré patterns, and multidimensional crystallography.

## II. DODECAGONAL TILINGS AS AN AVERAGE OF TRIANGULAR LATTICES

Let us consider a pair of triangular lattices rotated with respect to each other by an angle of $\pi/6$. In the most general case, while preserving the common center of mass, the lattices can be shifted relative to the origin by the vectors $\mathbf{r}$ and $-\mathbf{r}$ and the coordinates of their crystallographic positions read

$$\mathbf{r}_i^{(1)} = n_0^i \mathbf{a}_0 + n_2^i \mathbf{a}_2 + \mathbf{r}, \tag{1}$$

$$\mathbf{r}_i^{(2)} = n_1^i \mathbf{a}_1 + n_3^i \mathbf{a}_3 - \mathbf{r}, \tag{2}$$

where $\mathbf{a}_j = a\langle \cos(\pi j/6 - \pi/4), \sin(\pi j/6 - \pi/4) \rangle$ are the basis translations of the lattices, $a$ is the period of triangular lattices, $n_j^i$ are integer. Even $(j = 0,2)$ and odd $(j = 1,3)$ indices define the basis of the first and second lattices, respectively.

Then, the midpoint coordinates $(\mathbf{r}_i^{(1)} + \mathbf{r}_i^{(2)})/2$ do not depend on $\mathbf{r}$ and can be rewritten as

$$\mathbf{R}_i = \sum_{j=0}^{3} \frac{n_j^i \mathbf{a}_j}{2} \tag{3}$$

Thus, the four integers $n_j^i$ specify each midpoint.

The vector $\mathbf{A}_i$, which is half the difference between vectors (1) and (2) can be written in a similar form:

$$\mathbf{A}_i = \mathbf{r} + \sum_{j=0}^{3} \frac{(-1)^j n_j^i \mathbf{a}_j}{2}. \tag{4}$$

Using Eqs. (3) and (4), we assume that $|\mathbf{A}_i|$ is limited by some maximum value $A_{\max}$. Geometrically, this means that the tiling includes only those midpoints (3), whose generating positions $\mathbf{r}_i^{(1)}$ and $\mathbf{r}_i^{(2)}$ are closer to each other than $2A_{\max}$. Under this condition, the structure of the resulting tilings depends solely on $A_{\max}$, always consisting of only a few types of tiles. For $A_{\max} \lessapprox 0.285a$, the tiling contains shields and narrow rhombi in addition to squares and triangles. At $A_{\max} \approx 0.286a$, all shield tiles disappear being replaced by additional narrow rhombi, squares, and triangles. Finally, tiles in the form of triangular stars appear at larger values of $A_{max} > 0.295a$. Figure 1(a) is plotted for the case $A_{\max} \approx 0.286\mathrm{a}$ and $\mathbf{r} = 0$. This choice of parameters simplifies the analysis of the pattern. Near the origin in Fig. 1(a), it is easy to see that the tiling edge length satisfies $l_{ed} = a \cos(\pi/12)$. For convenience, we adopt the normalization $a = 1/\cos(\pi/12)$, fixing $l_{ed} = 1$. Hereafter, all conditions on the length of $\mathbf{A}_i$ are expressed in these units with $l_{ed} = 1$.

Relations between Eqs. (3) and (4) and parallel- and perpendicular-space coordinates used in multidimensional crystallography are discussed in more detail in Sec. V. Below we derive quasicrystalline tilings without relying on multidimensional crystallography at all, thereby making our work accessible to a broader readership.

To construct tilings shown in Figs. 1(b)-1(d), we first select a broad set of candidate nodes that includes all nodes of the final tiling. Specifically, we consider as candidate nodes all midpoints satisfying $|\mathbf{A}_i| < A_{\max}$, where $A_{\max}$ is chosen sufficiently large. For the tilings shown in Figs. 1(b) and 1(c), $A_{\max}$ should not be smaller than 0.32.

Next, we introduce a cutoff radius $r_0$ chosen arbitrarily from the interval $l_0 < r_0 < 1$, where $l_0 = \sqrt{2 - 2\cos(\pi/6)}$ is the length of the shorter diagonal of the narrow rhombus. For each candidate midpoint, we count the number $N_n$ of neighboring candidates within this radius that have a smaller value of $|\mathbf{A}_i|$.

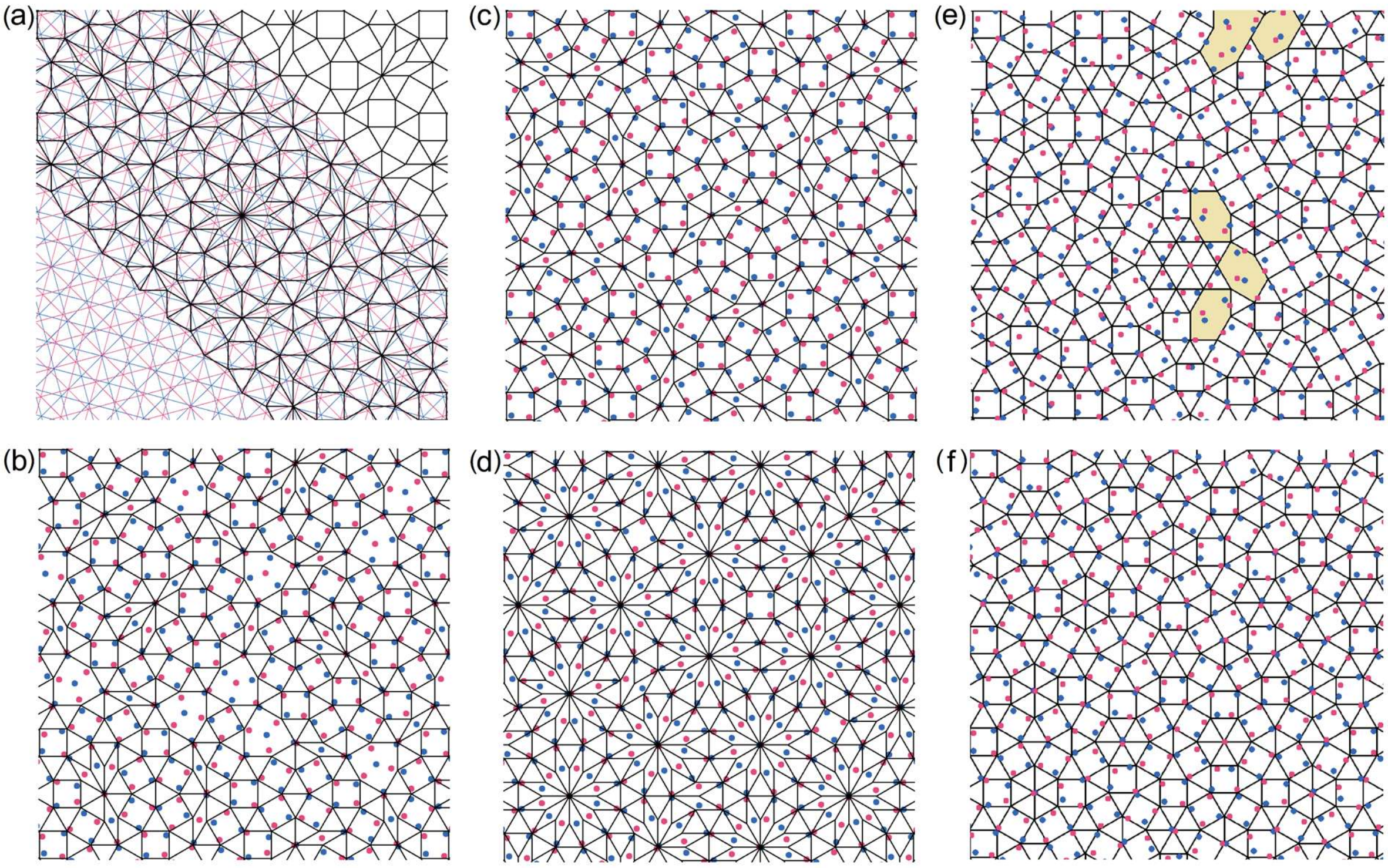

**FIG. 1.** Dodecagonal tilings obtained as constrained averages of two triangular lattices. (a) Square–triangle (S–T) tiling with narrow rhombi constructed for $A_{\max} \approx 0.286a$. The tiling is superimposed on two triangular lattices (shown by red and blue lines) sharing a common origin. (b) S–T tiling with shields. (c)–(d) Two different S–T tilings with narrow rhombi. (e)–(f) S–T tilings with and without defects. Tilings (b)-(f) are obtained by imposing specific geometric constraints on the length of vectors $\mathbf{A}_i$; see the main text. Tilings (e)-(f) are assembled as growing clusters within an expanding circular region. In cases (b)-(f), the triangular lattices are shifted with respect to the origin. The choice $\mathbf{r} = 0$ results in some deviations from the typical local order occurring at the origin and/or along the symmetry planes of the superimposed lattices. The lattice positions are indicated by blue ($j$=0,2) and red ($j$=1,3) points, where $j$ is defined in the main text after Eq. (2).

Notably, any choice of $r_0$ from this interval yields the exact same tiling. By varying only the maximum allowed value of $N_n$ (e.g., $N_n = 0$, $N_n \leq 1$ or $N_n \leq 2$), we select different subsets of midpoints, thereby obtaining the distinct tilings shown in Figs. 1(b)-1(d), respectively.

Specifically, for $N_n = 0$, no tiling nodes can lie within the short-diagonal distance $l_0$ of each other; this forbids narrow rhombi and yields the tiling with shields [Fig. 1(b)]. Relaxing the condition to $N_n \leq 1$ allows pairs of vertices to be separated by $l_0$, replacing shields with narrow rhombi [Fig. 1(c)]. Finally, the condition $N_n \leq 2$ allows narrow rhombi to share edges and consequently form dodecagonal stars [Fig. 1(d)].

Note that the tiling in Fig. 1(d) has not been described in the literature to our knowledge; it resembles the one shown in Fig. 4(d) of Ref. [26] but contains fewer dodecagonal stars and a larger proportion of square tiles. Tilings shown in Figs. 1(b) and 1(c) are discussed in Ref. [26].

The construction of original tiling shown in Fig. 4(d) of Ref. [26] is a bit more cumbersome. For that purpose, one can modify the tiling shown in Fig. 1(b): inside each shield there are three vacant positions, and a tiling node needs to be added at the position with the smallest $|\mathbf{A}_i|$ value**.**

The proposed algorithms are robust to variations in both $r_0$ and $A_{\max}$ values. Increase of $A_{\max}$ expands the set of candidate midpoints, the algorithm becomes slower but yields the same packing. In this context, we note that the selection of tiling nodes using an acceptance domain (AD) [26] is extremely sensitive to its precise shape and is therefore not robust.

It is also worth noting that the superposition of the triangular lattices and the corresponding dodecagonal tiling [see Figs. 1(b)–1(d)] exhibits a self-similarity property. If the lattice period and $A_{\max}$ are simultaneously increased or decreased by a factor of $\tau = \sqrt{3} + 2$, where $\tau$ is the self-similarity coefficient, the algorithm described above yields the same tiling with unit-length edges. We emphasize that there is no need to increase the value of $A_{\max}$ provided the latter is sufficiently large. Reducing $A_{\max}$ is not necessary either, although omitting this reduction makes the algorithm slower.

The S–T tilings with shields and narrow rhombi discussed above are found in a number of dodecagonal structures [5,6,11, 44-45]. However, the most common order in dodecagonal systems is purely square–triangular, without additional tile types [7-9,11-15,46]. Such packings cannot be obtained either within the AD concept or by conventional cut-and-project and analogous methods since an ideal self-similar S-T tiling [25] has the fractal AD [47]. In contrast, by averaging superimposed triangular lattices, one can construct perfect S-T tilings. For that purpose, we *assemble* S-T clusters in an expanding ring-shaped region by sequentially selecting nodes from a set of midpoints satisfying $|\mathbf{A}_i| < A_{max}$, where the value of $A_{max}$ must be at least twice as large as the one used when constructing the tilings shown in Figs. 1(c) and 1(d).

The nodes are added to the growing cluster sequentially, step by step. At each step, a subset of candidate nodes is chosen. They must be in the ring-shaped region, which is characterized by inner and outer radii, $R_{\min}$ and $R_{\max}$. We define $R_{\min}$ as the minimum distance from the origin to the closest candidate node. In addition, the candidate nodes must be at a unit distance from at least one of the already selected nodes and must not be closer than a unit distance to any other already added node.

At each step, among the candidates, the node with the minimal value of $|\mathbf{A}_i|$ is added to the cluster. If there are several candidate nodes with the same minimal value of $|\mathbf{A}_i|$, then the choice among them is made at random. After each added node, $R_{\min}$ is recalculated and the next step is performed.

If $R_{\max} = \infty$, the assembly results in structures with significant empty areas. If $R_{\max}$ is close to $R_{\min}$, structures with point defects appear. Figure 1(e) shows such a tiling, where $R_{\max} = R_{\min}$ and $A_{max} = 1$. A similar defective S-T order has been observed, for example, in $CoFe_2O_4$–$Fe_3O_4$ systems [18]. At $R_{\max} \approx R_{\min} + 1$, the assembly yields S-T tilings with defects in the form of shields. At $R_{\max} \approx R_{\min} + 0.2$ and $A_{max} = 1$, highly ordered S–T clusters are formed; see the cluster fragment in Fig. 1(f). Examples of such low defective S-T clusters can be found in Supplemental Material; see Fig. S1 [48]. Note that although the tilings obtained in this way contain mainly squares and triangles, they differ from the inflation tiling formed exclusively by non-overlapping 12-fold wheels (here and below, a ‘wheel’ denotes a characteristic motif of square-triangle order consisting of 19 vertices that form a regular dodecagon surrounding a hexagon).

Even more structurally perfect tilings, composed predominantly of non-overlapping wheels, can be obtained by completing square and triangular tiles at every step. Specifically, all 90° and 120° triangles that arise during cluster growth are immediately completed into squares and pairs of equilateral triangles, respectively; see Supplemental Material, Fig. S2 [48]. However, the S–T structures typically observed in nature are less perfect and appear to contain only limited groups of several non-overlapping wheels [17, 49]. S–T packing containing overlapping wheels (with the distance between their centers equal to $\sqrt{3}+1$ rather than $\sqrt{3}+2$) has been observed in Mn-based alloys [8]. In most soft-matter systems, the S–T order is considerably more defective than in the tilings shown in Figs. 1(e) and 1(f). Such defective tilings can be obtained, for example, by adding to the vector $\mathbf{r}$ [see Eq. (4)] a bounded random function that varies smoothly with the coordinates.

## III. RELATIVE DISTORTION OF TRIANGULAR LATTICES AND RESULTING PERIODIC APPROXIMANTS

In multidimensional crystallography, a linear phason strain is conventionally defined as a linear dependence of the perpendicular-space coordinates on the parallel-space ones [50]. This strain modifies the set of hyperlattice nodes selected by the AD, thereby changing the resulting structure. In the standard nD description of a phason strain, the parallel-space translations are kept fixed, whereas the AD is modified consistently with the strain [51]; otherwise, the reconstructed structure would contain defective tiles. A linear phason strain also changes the average symmetry of a quasicrystal and is conventionally regarded as the underlying mechanism by which a QC is transformed into a related crystalline phase, namely, a periodic approximant.

To develop our approach further, we assume that the first of the superimposed triangular lattices is deformed by a nonsymmetric distortion tensor $\hat{\boldsymbol{\epsilon}}$, whose antisymmetric part describes a small rotation of the lattice as a whole. If the second lattice were deformed in the same way, the resulting effect would be a conventional homogeneous distortion of the entire structure. However, if the second lattice were instead deformed by the tensor $-\hat{\boldsymbol{\epsilon}}$, the resulting distortions would be orthogonal, in the group-theoretical sense, to those associated with a homogeneous distortion.

In the case of inhomogeneous distortions, the following relations hold:

$$\mathbf{R}'_i = \sum_{j=0}^{3} \frac{n^i_j \left( \mathbf{a}_j + (-1)^j \hat{\boldsymbol{\epsilon}} \mathbf{a}_j \right)}{2}, \tag{5}$$

$$\mathbf{A}'_i = \mathbf{A}_i + \hat{\boldsymbol{\epsilon}}\mathbf{R}_i, \tag{6}$$

where the primed quantities $\mathbf{R}'_i$ and $\mathbf{A}'_i$ refer to the deformed state.

Utilization of Eq. (5) leads to small changes in the distances between the nodes. Nevertheless, the tiling-construction algorithms based on comparisons of the modified quantities $A'_i$ continue to work if the admitted interval for cutoff radius $r_0$ is slightly reduced to accommodate these changes.

Direct inspection shows that the simplest tensors of the form

$$\begin{pmatrix} \alpha & -\beta \\ \beta & \alpha \end{pmatrix} \text{ (a) and } \begin{pmatrix} \alpha & \beta \\ \beta & -\alpha \end{pmatrix} \text{ (b)} \tag{7}$$

reduce the 12-fold quasicrystalline symmetry to 6-fold and 4-fold symmetry, respectively. Note that the components of the hexagonal distortion (7a) are irreducible and, taken separately, lower the symmetry to two inequivalent $C_{6v}$ subgroups of the original $C_{12v}$ group. The diagonal and anti-diagonal components of the second tensor, representing a pure deformation, span the same two-dimensional representation of the $C_{12}$ group. The antidiagonal deformation gives rise to tilings with $C_{4v}$ symmetry, whereas the diagonal deformation leads to tilings with $C_4$ symmetry.

Figures 2(a)–2(d) show four variants of the basis vector shifts, corresponding to different choices of nonzero coefficients in the tensors (7). These shifts can be obtained by a conventional group-theoretical analysis similar to that used in the symmetry analysis of molecular vibrations. The planar distortions of two pairs of basis vectors have eight degrees of freedom. Of these, two degrees of freedom correspond to a uniform translation of both pairs as a whole, while one degree of freedom describes their uniform rotation, and another corresponds to a uniform breathing mode. The remaining four degrees of freedom are precisely those illustrated in Fig. 2.

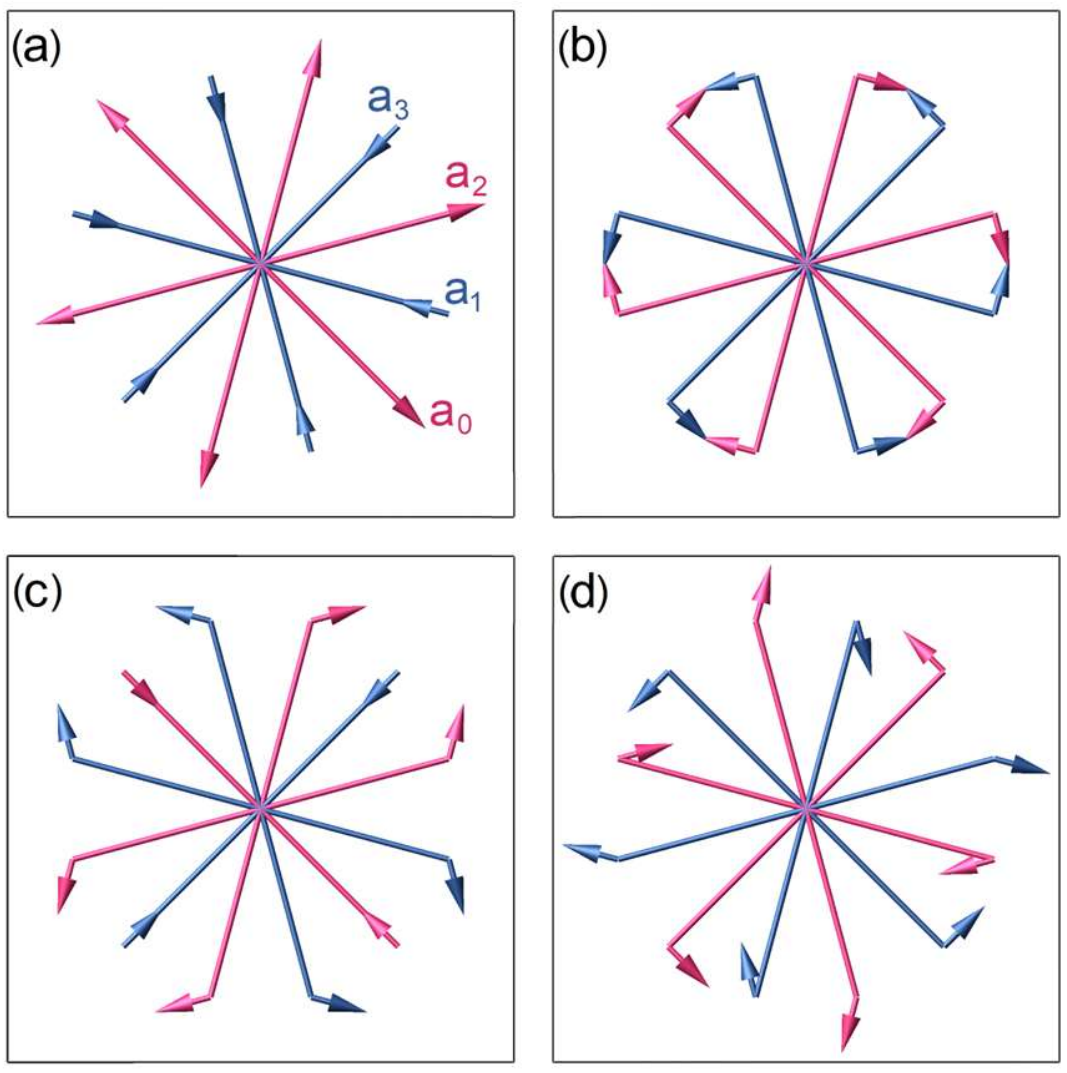

**FIG. 2.** Irreducible shifts of the basis vectors of two superimposed triangular lattices. (a)-(b) Changes in the basis vectors under the hexagonal distortions with ($\alpha = \alpha_0, \beta = 0$) and ($\alpha = 0, \beta = \beta_0$), respectively; see tensor (7a). (c)-(d) Changes in the basis vectors under the square deformations with ($\alpha = \alpha_0, \beta = 0$) and ($\alpha = 0, \beta = \beta_0$), respectively; see tensor (7b).

The two variants of the hexagonal distortion span two distinct one-dimensional irreducible representations of the group $C_{12}$ , whereas the pair of deformations preserving 4-fold symmetry spans a two-dimensional irreducible representation. In the present theory, the distortion tensors of the triangular lattices have equal magnitudes and opposite signs.

Accordingly, the two hexagonal distortions can be interpreted geometrically as antiphase rotations of the lattices and as the expansion of the first lattice coupled with the contraction of the second.

The deformation with $C_{4v}$ symmetry shown in Fig. 2(c) corresponds to the antidiagonal component of tensor (7b). For this deformation, the changes in the basis vectors of the first triangular lattice are obtained by reflecting these vectors in the plane perpendicular to the vector (1,-1), followed by scaling by a factor $\beta$. The changes in the basis vectors of the second lattice are obtained by reflecting them in the same plane and subsequently scaling by a factor $-\beta$. The changes in the basis vectors shown in Fig. 2(d) can be obtained analogously, using reflection in the plane perpendicular to the vector (1,0).

Let us now consider how periodic approximants arise within this approach. Such structures occur only for specific values of the deformation amplitude. If a set of four indices $\{n_j^A\}$ defines a translation of an approximant, then the following vector must vanish:

$$\mathbf{V} = \sum_{j=0}^{3} \frac{(-1)^j n_j^A (\mathbf{a}_j + \Delta\mathbf{a}_j)}{2}. \tag{8}$$

Here, $\Delta\mathbf{a}_j = (-1)^j \hat{\boldsymbol{\epsilon}}\mathbf{a}_j$. Note that $\mathbf{V}$ is a direct analog of the vector $\mathbf{A}_i$ in Eq. (4): it is equal to the half-difference of the lattice position coordinates for the approximant translations. At the midpoints defining the translations, two deformed lattices must perfectly coincide; therefore, their half-difference must equal zero. Equations (7) and (8), together with the deformations of the basis vectors shown in Fig. 2, allow one to determine the deformation amplitudes that produce periodic approximants. In general case, to obtain 4 components of tensor $\hat{\boldsymbol{\epsilon}}$ one needs to solve two instances of the equation $\mathbf{V} = 0$, each corresponding to a different basis translation of the approximant.

In periodic approximants with $C_{6v}$ and $C_{4v}$ symmetries, the basis translations are orientationally equivalent, so it is sufficient to solve only one instance of the equation $\mathbf{V} = 0$. Four such highly symmetric approximants of the tiling shown in Fig. 1(d) are presented in Figs. 3(a)–3(d). The deformation shown in Fig. 2(a) preserves the mirror planes passing through the vectors $\mathbf{a}_j$. Let us consider the plane passing through the vector $\mathbf{a}_1$. Since it is located between the vectors $\mathbf{a}_0$ and $\mathbf{a}_2$, the related approximant translation must have the following indices $\{n_j^A\} = \langle n, m, n, 0 \rangle$, where $n$ and $m$ are integers. Substituting these indices into Eq. (8) yields the scalar condition $\sqrt{3}n(1 + \alpha) - m(1 - \alpha) = 0$, which gives:

$$\alpha = \frac{m - \sqrt{3}n}{m + \sqrt{3}n}. \tag{9}$$

Equations (5) and (9) allow us to obtain the period length $L_h^{(1)}$ of the approximant considered:

$$L_h^{(1)} = \frac{2\sqrt{3}nm}{\sqrt{3}n + m} a. \tag{10}$$

The approximant shown in Fig. 3(a) corresponds to the indices $(3,5)$, which yield the deformation amplitude $\alpha = s_0 \approx -0.019$. Also, we note that the sign of $\alpha$ changes under the substitution $(n, m) \rightarrow (m, 3n)$.

For the case shown in Fig. 2(b), the mirror planes lie between the vectors $\mathbf{a}_j$. Since the vectors $\mathbf{a}_0 + \mathbf{a}_3$ and $\mathbf{a}_1 + \mathbf{a}_2$ lie within such a mirror plane, for hexagonal approximants of the second type, it is convenient to choose the translation $\langle n, m, m, n \rangle$. Equation (8) is then reduced to $\sqrt{2}n(1 - \beta) = \sqrt{2 + \sqrt{3}}\,m + \sqrt{2 - \sqrt{3}}\,m\beta$, which leads to

$$\beta = \frac{2n - m - \sqrt{3}m}{2n - m + \sqrt{3}m}. \tag{11}$$

It is worth noting that Eq. (11) is algebraically identical to Eq. (9) via the substitution $m \rightarrow n$ and $n \rightarrow (n + m)/2$, and both expressions yield the exact same set of deformation amplitudes.

The period length $L_h^{(2)}$ of the second hexagonal approximant reads

$$L_h^{(2)} = \frac{2\sqrt{6}nm}{2n - m + \sqrt{3}m} a. \tag{12}$$

For both types of hexagonal approximants, changing the sign of the deformation amplitude rotates the approximant by $30^\circ$.

By projecting the deformed basis vectors onto a preserved symmetry plane, one can derive expressions for the deformation amplitudes and periods of square-lattice approximants: they have the same form as Eqs. (11) and (12). In this case, however, changing the sign of the deformation amplitude does not rotate an approximant; instead, it produces another inequivalent tiling with a $\sqrt{3}$-times larger period.

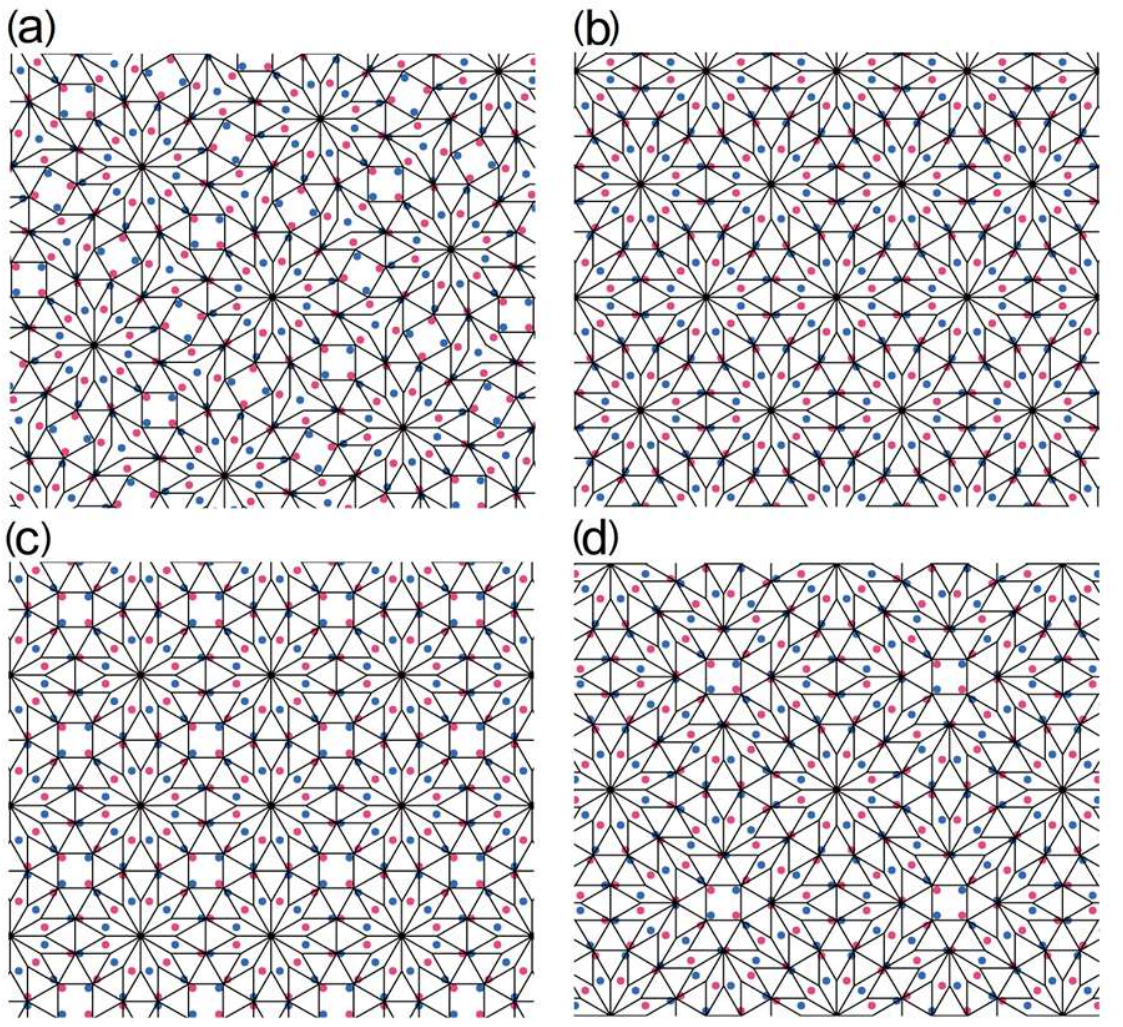

**FIG. 3.** Some periodic approximants of the tiling shown in Fig. 1(d). (a)-(b) Two hexagonal periodic approximants that correspond to different one-dimensional representations of the group $C_{12}$ . For the first and second approximants, $(\alpha = s_0, \beta = 0)$ and $(\alpha = 0, \beta = s_0)$, respectively. (c)-(d) Two periodic approximants with $C_{4v}$ symmetry, obtained using the deformation of the basis vectors shown in Fig. 2(c). In their construction $(\alpha = 0, \beta = s_0)$ and $(\alpha = 0, \beta = -s_0)$ are assumed, respectively. In addition, the condition $\mathbf{r} = 0$ is imposed. On the one hand, it ensures the rotational symmetry ($C_{6v}$ or $C_{4v}$) of the approximants; on the other hand, this degeneracy leads to the appearance of additional tiles [the stars in Fig. 3(a)], which are absent in the original tiling. Nonzero $\mathbf{r}$ value can result in structurally distinct approximants with the same periodicity.

The cluster-growth approach described in the preceding section can also be applied to the averaging of deformed triangular lattices, allowing us to assemble approximants composed exclusively of square and triangular tiles. One can show that in the case of tile completion, the presented approach is equivalent to the more complicated algorithm introduced in Ref. [52], in which the attachment of a particle to the cluster is controlled by a phenomenological binding energy that depends on the magnitude of the perpendicular distance from the particle to its possible position. Consequently, numerical simulations performed using either algorithm yield the same S–T approximants; examples of such approximants are presented in Fig. 5 of Ref. [52].

Due to utilization of Eq. (5), the tile shapes depend on $\hat{\boldsymbol{\epsilon}}$ amplitudes in the approximants; furthermore, a homogeneous second-order strain of the approximant structure appears. Nevertheless, since the tensor $\hat{\boldsymbol{\epsilon}}$ is small, these effects are invisible on the scale of Fig. 3. If desired, all of them can be eliminated completely by using Eq. (3) instead of Eq. (5) when constructing tilings.

As a final remark of this Section, we note that the indexing scheme for the achiral approximants presented above is not unique. Such approximants can alternatively be classified by the indices $(p, q)$ of the vector $p\mathbf{a}_0 + q\mathbf{a}_2$, which after the deformation becomes a basis translation of the approximant. For example, under this indexing convention, the approximants shown in Figs. 3(b) and 3(c) are characterized by the index pair (3,1), whereas the approximant in Fig. 3(d) is characterized by (5,2). The drawback of the alternative indexing scheme is that it leads to more cumbersome expressions for the deformation amplitudes.

## IV. DODECAGONAL TILINGS WITH DEFORMED PENTAGONS AS AN AVERAGE OF TWO HONEYCOMB LATTICES

Honeycomb and triangular lattices are dual: the vacancies of one lattice correspond to the positions of the other, and vice versa. Since a honeycomb lattice can be obtained from a triangular one by excluding every third position, the average of two honeycomb lattices can be constructed by simply imposing an additional constraint on the indices in Eqs. (1)-(4):

$$
\begin{gathered}
\left(2n_0^i + n_2^i\right) \bmod 3 \neq 0 \text{ and} \\
\left(2n_1^i + n_3^i\right) \bmod 3 \neq 0.
\end{gathered}
\tag{13}
$$

The honeycomb lattices introduced in this way have unit cells three times larger than those of the triangular ones used above, while retaining the same nearest-neighbor distance $a$. Therefore, the simplest dual tiling (i.e. the one obtained by averaging the honeycomb lattices) turns out to be structurally related to those considered in Section II.

By applying the node-selection algorithm from Sec. II with $A_{\max} \geq 0.32$ and taking Eq. (13) into account, one can obtain the simplest tiling with $N_n = 0$; see Fig. 4(a). The tiling has been previously derived within the density-wave and Landau-theory approaches [28], and its nodes have been shown to correspond to the positions of maxima in the electron-density distribution of the columnar liquid quasicrystal studied in Ref. [13]

It is of interest to consider a tiling whose nodes satisfy relations dual to Eq. (13),

$$
\begin{gathered}
\left(2n_0^i + n_2^i\right) \bmod 3 = 0 \text{ and} \\
\left(2n_1^i + n_3^i\right) \bmod 3 = 0.
\end{gathered}
\tag{14}
$$

Using the triangular lattices with basis vectors $\mathbf{a}_j$ [see Eq. (3)] and indices (14) one can obtain an S-T tiling with narrow rhombi. The tiling is scaled by a factor of $\sqrt{3}$, and Fig. 4(b) shows its superposition with the tiling containing deformed pentagons.

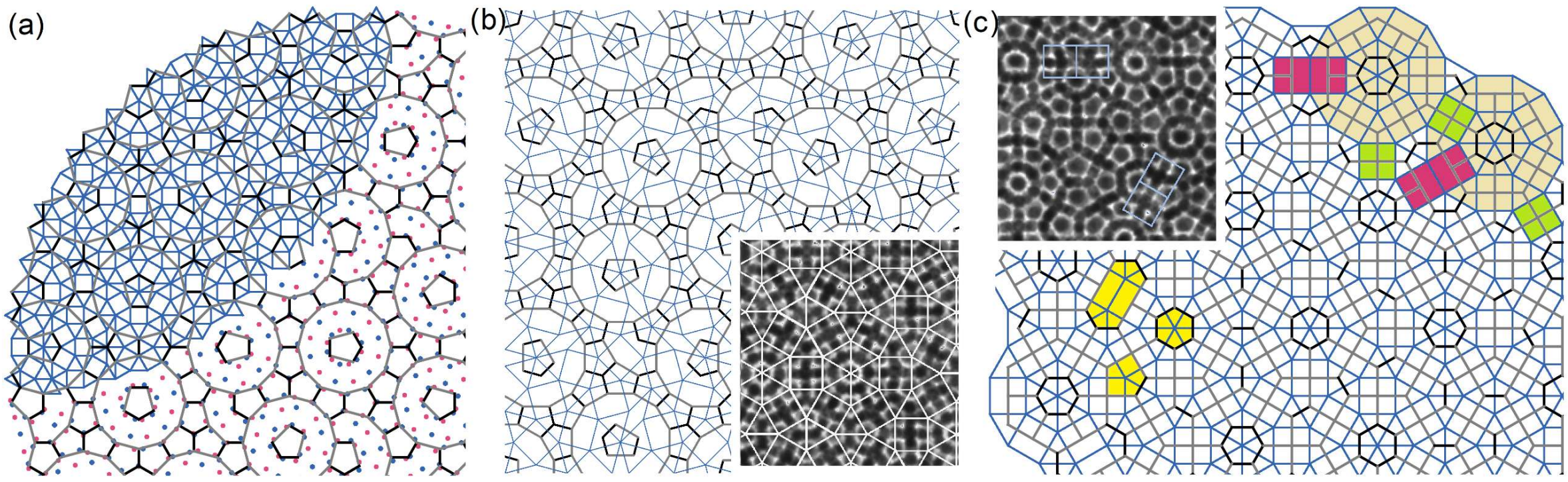

**FIG. 4.** Dual dodecagonal tilings and their structural relationships with the tilings considered in Sec. II. (a) Tiling composed of deformed pentagons. The ratio of the long and short edge lengths of the pentagons is $\sqrt{2}$. The tiling vertices are located at the midpoints between the sites of two honeycomb lattices, indicated by red and blue circles. Some vertices of the tiling coincide with vertices of a square-triangle tiling containing narrow rhombi. The overlap with this tiling is shown in the upper-left portion of the panel. (b) Superposition of the scaled square-triangle (S-T) tiling containing narrow rhombi and the tiling with deformed pentagons. The inset shows a small fragment of a self-similar S-T tiling that contains neither narrow rhombi nor adjacent square tiles and can be decorated by identical deformed pentagons. The structural units of the monodisperse colloidal nanocrystal [18] are located at the nodes of the S-T tiling. (c) Larger fragment of a self-similar S-T tiling, which necessarily contains adjacent square tiles. Its dual tiling, shown by short black and long gray lines, consists of deformed pentagons together with regular and flattened hexagons (examples of these tiles are highlighted at the bottom left of the figure). Pink rectangles mark pairs of adjacent square tiles. Rotation of the wheel highlighted in yellow by $30^\circ$ eliminates one such pair but creates another one with a green square. The inset shows a fragment of the same colloidal crystal containing adjacent square tiles. The TEM images in the insets are adopted from Ref. [18].

Another dodecagonal tiling, composed predominantly of identical deformed pentagons, can be obtained by rearranging a dodecagonal S-T tiling that has no additional tiles. For that purpose, we take the centers of the square and triangular tiles as the vertices of the constructed tiling. The shorter side of the deformed pentagonal tile then corresponds to the distances between the centers of neighboring triangles, whereas its longer side corresponds to the distances between the centers of neighboring square and triangular tiles. To ensure that the edges of the constructed tiling possess only these two lengths, the parent S-T tiling must contain no adjacent square tiles and therefore cannot be self-similar [53]. Indeed, after the first inflation, the wheels cannot be arranged without generating adjacent square tiles. Two wheels containing adjacent square tiles are highlighted in the upper-right part of Fig. 4(c).

Nevertheless, a sufficiently small fragment of an ideal self-similar S-T tiling can be decorated with identical deformed pentagons and regular hexagons [inset in Fig. 4(b)]. This construction was used to rationalize the structures observed in transmission electron microscopy images of monodisperse colloidal nanocrystals [18]. A closer inspection of the images reported in the same work, however, reveals pairs of adjacent square tiles [inset in Fig. 4(c)]. Such neighboring square tiles produce flattened hexagons in the dual tiling. As illustrated in Fig. 4(c), rotating either wheel highlighted in pale yellow by $30^\circ$ eliminates a pair of adjacent square tiles marked in pink but creates another such pair elsewhere.

Finally, the tiling dual to the S–T tiling constructed in Sec. II can also be regarded as the average of two honeycomb lattices. The centers of the triangular tiles of the S–T tiling [shown in Fig. 1(f)] are located at the midpoints between the positions of the two honeycomb lattices, whose nearest-neighbor distance is $\sqrt{3}$ times smaller than the period of the triangular lattices used to construct the original S-T tiling. The centers of the square tiles do not coincide with the midpoints between the positions of the honeycomb lattices. However, as before, the tiling edges can be obtained by connecting the centers of appropriate triangular tiles.

## V. DISCUSSION AND CONCLUSION

Here, we have shown that many dodecagonal tilings can be obtained as the constrained average of two symmetry-equivalent triangular lattices rotated by 30° with respect to each other. The period of these lattices is close to the edge length of the resulting dodecagonal tilings. Furthermore, the proposed framework has been successfully extended for constructing tilings derived from honeycomb lattices.

Our approach is conceptually related to the theory of moiré patterns [54], since in both cases the resulting tiling/pattern arises through the superposition of underlying structures. Extending this analogy, we note that the tiling regions where the six-fold axes of the hexagonal lattices exhibit maximum alignment possess the highest local symmetry and are similar structurally.

As is well-known, the moiré pattern in the 30° twisted bilayer graphene represents a dodecagonal quasicrystal, and this fact provides a useful framework for understanding its physicochemical properties [55-57]. Note, however, that most of the studies consider the bilayer structures with a small twist and in the latter case the moiré pattern appears to be periodic. This periodicity is determined by the differences between the reciprocal lattice vectors of the layers [58]. The highly symmetric dodecagonal case is essentially different: one can check that the reciprocal basis vectors of the considered tilings are concurrently the reciprocal basis vectors of the superimposed hexagonal lattices. These vectors coincide with the wave vectors of the critical density waves that are used in Landau crystallization theory [28,59]. Moreover, the smaller the distance $A_i$ between the positions of two lattices, the higher the interference maximum within the density wave description. However, the approach developed here is simpler to implement because it readily identifies midpoints that may be included in the tiling.

Unlike in twisted bilayer graphene, where the hexagonal lattices correspond to real layers, we use the virtual superimposed lattices and provide a simple geometrical interpretation of the key concepts of multidimensional crystallography. For dodecagonal tilings, along with the midpoint coordinates, which are given by the half-sum of the coordinates of the lattice positions, we analyze the half-difference $\mathbf{A}_i$ of these coordinates.

Even though Eq. (4), which defines $\mathbf{A}_i$ vectors, differs strongly from the usual form of perpendicular coordinates used in multidimensional crystallography, Eq. (4) closely resembles them. Indeed, in the well-known cut-and-project algorithm the nodes are included in the tiling if their perpendicular coordinates fall within a certain AD. Analogously, all three dodecagonal tilings deduced in Ref. [26] can be constructed using ADs that limit the values of $\mathbf{A}_i$ vectors.

In the case of the tiling with shields [see Fig. 1(b)], the AD for $\mathbf{A}_i$ vectors is a regular dodecagon whose sides are perpendicular to the translations $\mathbf{a}_j$; see Eqs. (1) and (2). The distance between the opposite sides of this dodecagon is equal to $a/2 = [2\cos(\pi/12)]^{-1}$.

The AD for the tiling with narrow rhombi [see Fig. 1(c)] has the form of a 12-ray star circumscribed around the dodecagon. Finally, when the AD is taken to be the larger dodecagon, whose vertices coincide with the vertices of the star, we obtain the tiling shown in Fig. 4(d) of Ref. [26]. When constructing these tilings, we suppose that $\mathbf{r} \neq 0$, so we do not consider whether points on the AD boundaries are included. As in multidimensional crystallography, the specific AD location (in particular, at the origin) can result in specific tiling defects.

The AD-based approach, although widely used in modern crystallography, may involve additional technical difficulties. First, even small changes in the AD boundary can alter the local tiling structure and generate defective tiles. Second, when a linear phason strain is introduced, the shape of the AD generally needs to be modified accordingly; otherwise, even an infinitesimal strain may lead to defective tiles. The approach developed here avoids the need to construct and adjust an AD explicitly. Instead, many dodecagonal tilings can be generated by imposing simple geometric constraints on values of $|\mathrm{A}_i|$ for neighboring midpoints; see Secs. II and IV.

Widely observed S–T dodecagonal structures that contain no additional tile types cannot be deduced within conventional cut-and-project approach. We obtain these structures as growing clusters of approximately circular shape. We assume that the growth region is located between two concentric circles; at each step, the attached node is located at an appropriate distance to the cluster and has the smallest $A_i$ value. Depending on the width of the growth region, either regular S–T clusters or those with shields grow. The existence of such a simple algorithm for assembling S–T clusters may explain the prevalence of this type of packings.

The proposed framework may be useful for studying the assembly and stability of perfect and defective S-T packings in various two-dimensional systems, since our findings open a route toward energy-based microscopic models, in which local interactions between structural units favor their location compatible with both triangular lattices. Furthermore, the approach of superimposed triangular lattices can be useful for the theory of structural transformations in S-T packings, since we have advanced the concept of linear phason strain. The latter, as we have shown, comes down to relative distortions of triangular lattices, which ultimately lead to quasicrystalline approximants.

Our theory can be extended to other symmetries. For example, the octagonal case is reduced to an average of two square lattices. Our preliminary results show that the well-known Ammann–Beenker tiling is very similar, by its construction algorithm, to the dodecagonal S–T tiling presented in Fig. 1(d). The vertices in both dodecagonal and octagonal tilings have no more than two nearest neighbors with smaller values of $A_i$ at distances shorter than the tiling edge.

In conclusion, we have shown that many dodecagonal tilings can be considered as a constrained average of two symmetry-equivalent triangular or honeycomb lattices that are rotated by 30° relative to each other. The approach developed here provides simple physical-space interpretations of the basic mathematical concepts used in multidimensional crystallography. Our work connects dodecagonal tilings, moiré-like interference phenomena, and density-wave descriptions. The results obtained provide valuable insights for developing microscopic models of quasicrystals and will be of interest to researchers dealing with moiré materials, various QCs, and multidimensional crystallography.

## ACKNOWLEDGMENTS

The authors acknowledge financial support from the Russian Science Foundation, Grant No. 22-12-00105-П.

## DATA AVAILABILITY

The data that support the findings of this article are available upon request.

[1] D. Shechtman, I. Blech, D. Gratias, and J. W. Cahn, Metallic phase with long-range orientational order and no translational symmetry, Phys. Rev. Lett. **53**, 1951 (1984).

[2] W. Steurer, Twenty years of structure research on quasicrystals. Part I. Pentagonal, octagonal, decagonal and dodecagonal quasicrystals, Z. Kristallogr. **219**, 391 (2004).

[3] W. Steurer, Quasicrystals: What do we know? What do we want to know? What can we know?, Acta Crystallogr. Sect. A **74**, 1 (2018).

[4] C. Janot, *Quasicrystals: A Primer* (Oxford University Press, Oxford, 1997).

[5] T. Ishimasa, H.-U. Nissen, and Y. Fukano, New ordered state between crystalline and amorphous in Ni–Cr system, Phys. Rev. Lett. **55**, 511 (1985).

[6] H. Chen, D.-X. Li, and K. H. Kuo, New type of two-dimensional quasicrystal with twelvefold rotational symmetry, Phys. Rev. Lett. **60**, 1645 (1988).

[7] S. Iwami and T. Ishimasa, Dodecagonal quasicrystal in Mn-based quaternary alloys containing Cr, Ni and Si, Philos. Mag. Lett. **95**, 229 (2015).

[8] T. Ishimasa, S. Iwami, N. Sakaguchi, R. Oota, and M. Mihalkovič, Phason space analysis and structure modelling of 100 Å-scale dodecagonal quasicrystal in Mn-based alloy, Philos. Mag. **95**, 3745 (2015).

[9] C. Xiao, N. Fujita, K. Miyasaka, Y. Sakamoto, and O. Terasaki, Dodecagonal tiling in mesoporous silica, Nature **487**, 349 (2012).

[10] S. Förster, K. Meinel, R. Hammer, M. Trautmann, and W. Widdra, Quasicrystalline structure formation in a classical crystalline thin-film system, Nature **502**, 215 (2013).

[11] D. V. Talapin, E. V. Shevchenko, M. I. Bodnarchuk, X. Ye, J. Chen, and C. B. Murray, Quasicrystalline order in self-assembled binary nanoparticle superlattices, Nature **461**, 964 (2009).

[12] J. Yuhara, K. Horiba, R. Sugiura, X. Li, and T. Yamada, Growth and composition of an ultrathin Ba–Ti–O quasicrystal film and its crystalline approximant on Pt(111), Phys. Rev. Mater. **4**, 103402 (2020).

[13] X. Zeng, B. Glettner, U. Baumeister, B. Chen, G. Ungar, F. Liu, and C. Tschierske, A columnar liquid quasicrystal with a honeycomb structure that consists of triangular, square and trapezoidal cells, Nat. Chem. **15**, 625 (2023).

[14] K. Hayashida, T. Dotera, A. Takano, and Y. Matsushita, Polymeric quasicrystal: Mesoscopic quasicrystalline tiling in ABC star polymers, Phys. Rev. Lett. **98**, 195502 (2007).

[15] T. M. Gillard, S. Lee, and F. S. Bates, Dodecagonal quasicrystalline order in a diblock copolymer melt, Proc. Natl. Acad. Sci. U.S.A. **113**, 5167 (2016).

[16] S. Fischer, A. Exner, K. Zielske, J. Perlich, S. Deloudi, W. Steurer, P. Lindner, and S. Förster, Colloidal quasicrystals with 12-fold and 18-fold diffraction symmetry, Proc. Natl. Acad. Sci. U.S.A. **108**, 1810 (2011).

[17] Y. Gao, B. Sprinkle, D. W. M. Marr, and N. Wu, Direct observation of colloidal quasicrystallization, Nat. Phys. **21**, 966 (2025).

[18] X. Ye, J. Chen, M. E. Irrgang, M. Engel, A. Dong, S. C. Glotzer, and C. B. Murray, Quasicrystalline nanocrystal superlattice with partial matching rules, Nat. Mater. **16**, 214 (2017).

[19] C. L. Henley, *Random tiling models, in Quasicrystals: The State of the Art*, edited by D. P. DiVincenzo and P. J. Steinhardt (World Scientific, Singapore, 1991), pp. 429–524.

[20] M. Oxborrow and C. L. Henley, Random square-triangle tilings: A model for twelvefold-symmetric quasicrystals, Phys. Rev. B **48**, 6966 (1993).

[21] T. Dotera, T. Oshiro, and P. Ziherl, Mosaic two-lengthscale quasicrystals, Nature **506**, 208 (2014).

[22] J.-H. Chen, C. Cai, and X.-J. Fu, Decagonal and dodecagonal quasicrystals obtained by molecular dynamics simulations, Chin. Phys. Lett. **36**, 036101 (2019).

[23] M. Engel and H.-R. Trebin, Self-assembly of monatomic complex crystals and quasicrystals with a double-well interaction potential, Phys. Rev. Lett. **98**, 225505 (2007).

[24] Z. Jiang, J. Zhang, M. Zhan, J. Si, J. Huang, H. Tong, and N. Xu, Rapid and high-quality formation of dodecagonal quasicrystals and their approximants using a purely mechanical approach, Natl. Sci. Rev. **13**, nwag244 (2026).

[25] P. Stampfli, A dodecagonal quasiperiodic lattice in two dimensions, Helv. Phys. Acta **59**, 1260 (1986).

[26] F. Gähler, *Crystallography of dodecagonal quasicrystals, in Quasicrystalline Materials*, edited by C. Janot and J. M. Dubois (World Scientific, Singapore, 1988), pp. 272–284.

[27] F. Gähler, Matching rules for quasicrystals: The composition–decomposition method, J. Non-Cryst. Solids **153–154**, 160 (1993).

[28] S. Roshal, O. V. Konevtsova, and S. B. Rochal, Flat quasicrystalline tilings in terms of density wave approach, Phys. Rev. B **112**, 174108 (2025).

[29] W. Steurer and T. Haibach, The periodic average structure of particular quasicrystals, Acta Crystallogr. Sect. A **55**, 48 (1999).

[30] S. B. Rochal and I. V. Lebedyuk, Linear continuous inhomogeneous strains of a quasicrystal lattice, Phys. Lett. A **250**, 152 (1998).

[31] A. Cervellino and W. Steurer, General periodic average structures of decagonal quasicrystals, Acta Crystallogr. Sect. A **58**, 180 (2002).

[32] W. Steurer, A. Cervellino, K. Lemster, S. Ortelli, and M. A. Estermann, Ordering principles in

decagonal Al–Co–Ni quasicrystals, CHIMIA **55**, 528 (2001).

[33] W. Steurer, Structural phase transitions from and to the quasicrystalline state, Acta Crystallogr. Sect. A **61**, 28 (2005).

[34] W. Steurer, Fascinating quasicrystals, Acta Crystallogr. Sect. A **64**, 1 (2008).

[35] S. Deloudi and W. Steurer, Higher-dimensional crystallography of N-fold quasiperiodic tilings, Acta Crystallogr. Sect. A **68**, 266 (2012).

[36] A. Strutz, A. Yamamoto, and W. Steurer, Basic Co-rich decagonal Al–Co–Ni: Average structure, Phys. Rev. B **80**, 184102 (2009).

[37] W. Steurer and S. Deloudi, Decagonal quasicrystals—What has been achieved?, C. R. Phys. **15**, 40 (2014).

[38] L. Zaidouny, T. Bohlein, J. Roth, and C. Bechinger, Periodic average structures of colloidal quasicrystals, Soft Matter **10**, 8705 (2014).

[39] D. Sutter-Widmer, S. Deloudi, and W. Steurer, Prediction of Bragg-scattering-induced band gaps in phononic quasicrystals, Phys. Rev. B **75**, 094304 (2007).

[40] W. Steurer and D. Sutter-Widmer, Photonic and phononic quasicrystals, J. Phys. D: Appl. Phys. **40**, R229 (2007).

[41] S. B. Roshal and I. V. Lebedyuk, Order parameter in the quasicrystal-crystal transformation, Crystallogr. Rep. **45**, 473 (2000).

[42] S. J. Ahn, P. Moon, T.-H. Kim, H.-W. Kim, H.-C. Shin, E. H. Kim, H. W. Cha, S.-J. Kahng, P. Kim, M. Koshino, Y.-W. Son, C.-W. Yang, and J. R. Ahn, Dirac electrons in a dodecagonal graphene quasicrystal, Science **361**, 782 (2018).

[43] S. B. Rochal and Y. A. Kozinkina, Theory of the defect-free phason strain in quasicrystals, Phys. Rev. B **72**, 024210 (2005).

[44] S. Schenk, E. M. Zollner, O. Krahn, B. Schreck, R. Hammer, S. Förster, and W. Widdra, Full real-space analysis of a dodecagonal quasicrystal, Acta Crystallogr. Sect. A **75**, 307 (2019).

[45] Y. Sakamoto, Defect structures in Frank–Kasper-type square–triangle tiling of multimodal cage-type mesoporous silicas, J. Phys.: Condens. Matter **29**, 124002 (2017).

[46] T. Dotera, Quasicrystals in soft matter, Isr. J. Chem. **51**, 1197 (2011).

[47] M. Baake, R. Klitzing, and M. Schlottmann, Fractally shaped acceptance domains of quasiperiodic square-triangle tilings with dodecagonal symmetry, Physica A **191**, 554 (1992).

[48] See Supplemental Material at http:// for additional notes and figures, which includes Ref. [52].

[49] Y. Matsushita, M. Ohta, N. Suzuki, M. Suzuki, A. Kitahara, and A. Takano, Nearly ideal random tiling with dodecagonal symmetry from pentablock quarterpolymers of the $AB_1CB_2D$ type, ACS Nano **18**, 17135 (2024).

[50] J. E. S. Socolar, Phason strain in quasicrystals, J. Phys. Colloques **47**, C3-217 (1986).

[51] M. Duneau and A. Katz, Quasiperiodic patterns, Phys. Rev. Lett. **54**, 2688 (1985).

[52] S. B. Rochal, A. S. Roshal, O. V. Konevtsova, and R. Podgornik, Proteinaceous nanoshells with quasicrystalline local order, Phys. Rev. X **14**, 031019 (2024).

[53] J. Roth, Restricted square-triangle tilings, Z. Kristallogr. **223**, 761 (2008).

[54] I. Amidror, The Theory of the Moiré Phenomenon, Vol. I: Periodic Layers (Springer, London, 2009).

[55] W. Yao, E. Wang, C. Bao, Y. Zhang, K. Zhang, K. Bao, C. K. Chan, C. Chen, J. Avila, M. C. Asensio, J. Zhu, and S. Zhou, Quasicrystalline 30° twisted bilayer graphene as an incommensurate superlattice with strong interlayer coupling, Proc. Natl. Acad. Sci. U.S.A. **115**, 6928 (2018).

[56] G. Yu, Z. Wu, Z. Zhan, M. I. Katsnelson, and S. Yuan, Dodecagonal bilayer graphene quasicrystal and its approximants, npj Comput. Mater. **5**, 122 (2019).

[57] S. Pezzini, V. Mišeikis, G. Piccinini, S. Forti, S. Pace, R. Engelke, F. Rossella, K. Watanabe, T. Taniguchi, P. Kim, and C. Coletti, 30°-twisted bilayer graphene quasicrystals from chemical vapor deposition, Nano Lett. **20**, 3313 (2020).

[58] D. V Chalin, D. I. Levshov, A. E. Myasnikova, and S. B. Rochal. Tight-binding approximation for bilayer graphene and nanotube structures: From commensurability to incommensurability between the layers, Phys. Rev. B **105**(4), 045402 (2022).

[59] S. B. Rochal, A. S. Roshal, O. V. Konevtsova, and R. Podgornik, Anomalous proteinaceous shells with octagonal local order, Phys. Rev. E **112**, 054403 (2025).

# Supplemental Material for

# “Dodecagonal tilings and their approximants as an average of two hexagonal lattices”

Daria A. Ryzhikova, Aleksey S. Roshal, Olga V. Konevtsova, Dmitrii V. Chalin and Sergei B. Rochal*

*Faculty of Physics, Southern Federal University, 344090 Rostov-on-Don, Russia*

## SQUARE-TRIANGULAR CLUSTERS OBTAINED WITHIN THE CLUSTER GROWTH MODEL

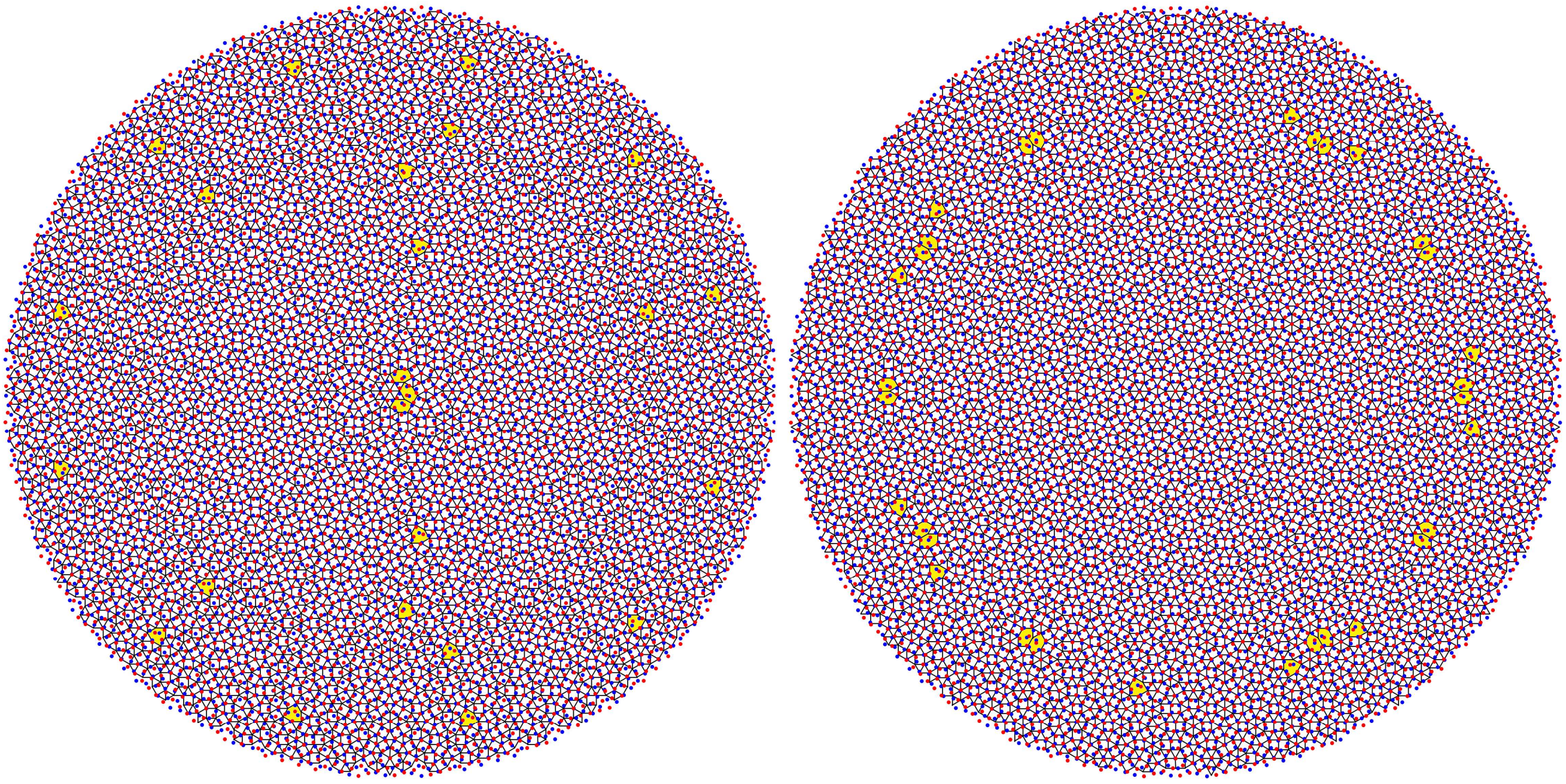

FIG. S1. Both low-defect S-T clusters containing ~5000 nodes are obtained at $R_{\max} \approx R_{\min} + 0.2$. Defective tiles are highlighted in yellow. Defect location depends on the relative shifts of the triangular lattices whose nodes are shown with red and blue circles.

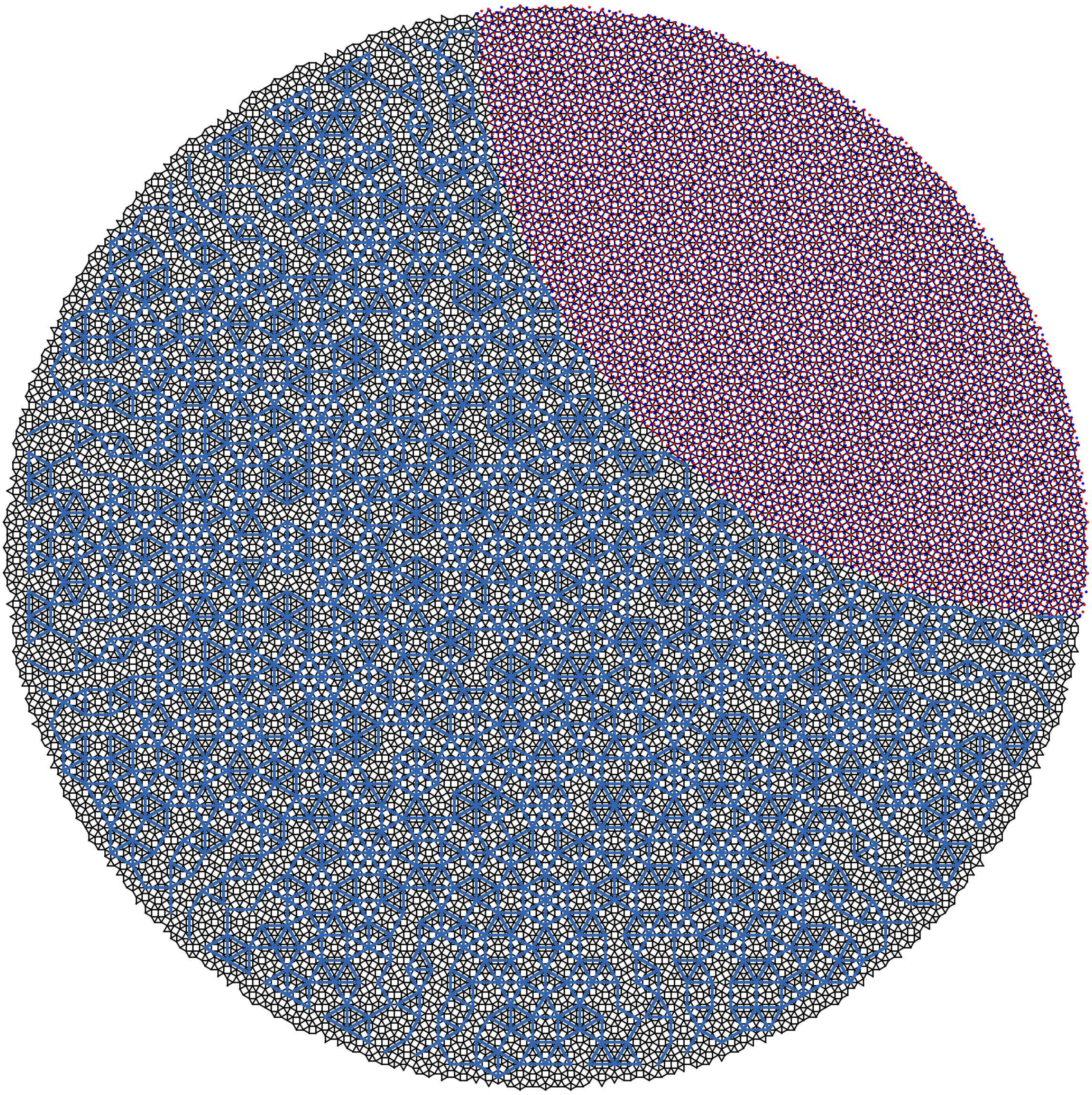

FIG. S2. Defect-free cluster containing ~20000 nodes is obtained at $R_{\max} \approx R_{\min} + 2.7$ and $A_{max} = 1$. During cluster assembly, triangles with 90° and 120° angles are immediately completed to form squares and pairs of equilateral triangles, respectively. A second-order tiling, whose vertices lie at the centers of the wheels, is superimposed on the bottom part of the cluster. This overlay shows that the S-T tiling is not perfectly self-similar.

The cluster-growth model considered in the main text represents a substantial modification of the approach [1]. Within that approach, it was found that the most structurally perfect clusters form when tile completion is employed and $R_{\max} - R_{\min} \approx \sqrt{3} - 1$. Numerical simulations show that the same conditions also yield the most structurally perfect clusters within the present model.

[1] S. B. Rochal, A. S. Roshal, O. V. Konevtsova, and R. Podgornik, Proteinaceous nanoshells with quasicrystalline local order, Phys. Rev. X **14**, 031019 (2024)